\documentclass[letterpaper]{article}

\usepackage[T1]{fontenc}

\usepackage{geometry}
\usepackage{setspace}

\usepackage[
  style=chem-acs,
  articletitle=true,
  doi=true
]{biblatex}
\usepackage{graphicx}
\usepackage{float}
\newfloat{scheme}{htbp}{los}
\floatname{scheme}{Scheme}
\floatname{chart}{Chart}
\newfloat{graph}{htbp}{loh}

\usepackage{chemformula} 
\usepackage[version = 4]{mhchem} 

\usepackage{authblk}
\author[1]{Tatiana Smoliarova*}
\author[1,4]{Patrick Steinkraus}
\author[2]{Andr{\'a}s Kov{\'a}cs*}
\author[1]{Marina Spasova}
\author[5]{Ecem Tiryaki}
\author[3]{Ver{\'o}nica Salgueiri\~no}
\author[2]{Rafal E. Dunin-Borkowski}
\author[1]{Michael Farle}
\affil[1]{Faculty of Physics and Center of Nanointegration (CENIDE), University of Duisburg-Essen, Duisburg, Germany}
\affil[2]{Ernst Ruska‑Centre for Microscopy and Spectroscopy with Electrons, and Peter Grünberg Institute, Forschungszentrum Jülich, Jülich, Germany}
\affil[3]{Departamento de Física Aplicada and CINBIO, Universidade de Vigo, Vigo, Spain}
\affil[4]{Kirchhoff-Institute for Physics, University of Heidelberg, 69120  Heidelberg, Germany}
\affil[5]{Nanomaterials for Biomedical Applications, Istituto Italiano di Tecnologia (IIT), via Morego 30, 16163, Genoa, Italy}

\title{Field-dependent magnetic states in dipole-coupled halves within Fe$_3$O$_4$@SiO$_2$ nanoellipsoids}
\date{*Emails: tatiana.smoliarova@uni-due.de, a.kovacs@fz-juelich.de}

\begin{document}

\maketitle

\begin{abstract}
  Field-dependent magnetic states in Fe$_3$O$_4$@SiO$_2$ nanoellipsoids arise from a two-halves morphology of the Fe$_3$O$_4$ core, which consists of two dipole-dipole-coupled ferrimagnetic halves separated by a narrow gap. Here, electron tomography is used to reconstruct the three-dimensional morphology of an individual Fe$_3$O$_4$@SiO$_2$ nanoellipsoid and to generate a digital twin for micromagnetic simulations of magnetic states along the corresponding hysteresis loop. The tomography-derived model reveals a substantially narrow field interval over which the two halves adopt an antiparallel magnetization configuration compared with a manually constructed model based on two-dimensional TEM projections. The reversal process is governed by the interplay between dipole-dipole coupling and the shape anisotropy of the two ferrimagnetic halves, while surface curvature and geometrical protrusions locally modify the demagnetizing field and influence the magnetization-reversal pathway. Guided by the simulated hysteresis loop, off-axis electron holography measurements were performed on an individual nanoellipsoid and experimentally resolved the parallel and antiparallel magnetic configurations. The results demonstrate that minor geometrical features can substantially alter the magnetization-reversal pathway, emphasizing the importance of realistic three-dimensional particle geometries for accurately describing hysteresis and magnetization reversal in polycrystalline soft magnetic materials.

\end{abstract}

\section*{Keywords}

Fe$_3$O$_4$@SiO$_2$ nanoellipsoids, off-axis electron holography, tomography-based micromagnetic model

\section{Introduction}
Magnetic nanoparticles are of interest for technologies ranging from energy conversion and data storage \cite{gutf2011} to environmental sensing \cite{gloag2019} and biomedical applications \cite{berry2003}. For biomedical use in particular, it is desirable to combine a strong response to an applied magnetic field with weak remanent stray fields, since persistent dipolar interactions between particles can promote aggregation after the external field is removed \cite{chin2002agglomeration}. One approach to achieving this behavior is to engineer nanoparticles that can adopt different internal magnetic configurations \cite{cowburn2000property, cowburn1999single, vemulkar2015highly}. Magnetostatically coupled magnetic subunits, for example, may support an antiparallel configuration with a reduced net magnetic moment while retaining the ability to switch into a parallel, higher-moment state under an applied field. Understanding how such states form and how they depend on particle morphology therefore requires a direct link between nanoscale structure and magnetic response.\\
Micromagnetic simulations provide a powerful framework for linking nanoscale structure to magnetic behavior \cite{landau1935}. However, most micromagnetic models rely on idealized geometries, including spheres \cite{sushruth2016, li2017}, cubes \cite{zhao2011, plumer2010, muxworthy2003, schabes1988}, nanoplates \cite{ccam2024, scholz2004, komogortsev2021, manzin2021, manzin20192}, nanowires \cite{bran2013, brajuskovic2022}, and self-assembled nanochains \cite{sedrpooshan2023, salgueirino2006one}. Although computationally convenient, such models can neglect variations in surface curvature, interfaces, gap geometry, and other morphological features that modify the local demagnetizing field and magnetization-reversal pathway.\\
Efforts to incorporate experimentally observed morphologies into micromagnetic simulations remain comparatively limited. One approach that stands out combines micromagnetic simulations with transmission electron microscopy (TEM), which can determine structure, measure chemical composition, map the magnetic field, and provide the exact shape of the nanostructure via electron tomography. Such approach has been used, for example, to reveal the magnetic state of a permalloy gyroid \cite{Llandro2020}, CoNi nanowires \cite{andersen2019}, and a metallic meteorite \cite{Kovacs2021}. Moreover, correlative quantitative high-resolution electron holography in TEM and micromagnetic simulations confirmed the formation of magnetic particle-like textures such as chiral bobbers \cite{zheng2018}, skyrmion braids \cite{Zheng2021} and hopfions \cite{zheng_hopfion_2023}. 
In our previous work, by Steinkraus et al. \cite{Steinkraus2025}, Fe$_3$O$_4$@SiO$_2$ nanoellipsoids with a characteristic two-halves morphology were investigated using a manually constructed micromagnetic model based on dimensions extracted from two-dimensional (2D) TEM projections. The model consisted of two ferrimagnetic Fe$_3$O$_4$ half-ellipsoids and predicted field-dependent parallel and antiparallel magnetic configurations. While this approach captured the overall particle architecture, 2D projections cannot fully reproduce the three-dimensional (3D) surface morphology, local curvature, or variations in the narrow gap separating the two magnetic halves.\\
Electron tomography provides direct access to the 3D morphology of individual nanoscale objects and is therefore well suited for constructing more realistic micromagnetic models \cite{midgley2009}. Although electron tomography is widely used in biological \cite{baumeister1999, frank2008, gan2012} and physical sciences \cite{ward2007, kaneko2008, slater2014, burdet2016}, its direct integration with micromagnetic simulations remains relatively uncommon. Lewis et al. \cite{lewis2020} used tomography-derived geometries to investigate stable vortex states in toroidal iron oxide nanoparticles, while Garnero et al. \cite{garnero2021single} combined tomography-based micromagnetic simulations with electron holography to identify an antivortex-like state in individual FeCo nanostars. Other 3D techniques, including focused ion beam tomography \cite{wilson2006}, atom probe tomography \cite{gault2021}, and ptychographic X-ray computed tomography \cite{dierolf2010}, have also been used to generate realistic geometries for micromagnetic modeling \cite{bolyachkin2024, einsle2016, einsle2018, donardelli2024}. Electron tomography, however, is particularly well suited to reconstructing the morphology of individual nanoparticles at the length scales relevant to local magnetic imaging using TEM.\\
Here, we investigate Fe$_3$O$_4$@SiO$_2$ nanoellipsoids from the same synthesis batch as those studied by Steinkraus et al. \cite{Steinkraus2025}, for a direct comparison between the previously used 2D-derived model and a realistic 3D representation of the same particle system. The nanoellipsoids consist of two dipole--dipole-coupled ferrimagnetic Fe$_3$O$_4$ halves separated by a narrow gap, a morphology formed during the topotactic transition of akaganite-magnetite ($\beta$-FeOOH to Fe$_3$O$_4$). We reconstruct the 3D morphology of an individual nanoellipsoid by electron tomography and use it to generate a digital twin for micromagnetic simulations. The simulations determine how the realistic particle morphology modifies the magnetization-reversal sequence and the field range over which parallel and antiparallel configurations are stabilized in comparison to the previous model. Guided by the simulated hysteresis loop, off-axis electron holography is then used to resolve the corresponding magnetic configurations experimentally in an individual nanoellipsoid. By directly correlating 3D morphology, micromagnetic behavior, and local magnetic induction, this work shows how small geometrical features influence the reversal pathway and the stability of low-stray-field antiparallel states relevant to the potential biomedical application of these nanoparticles. Furthermore, these results may shed light on the magnetisation reversal mechanism at grain boundaries in polycrystalline soft ferromagetic materials.

\section{Results and discussion}
\begin{figure*}
    \begin{center}
	\includegraphics[width=120mm]{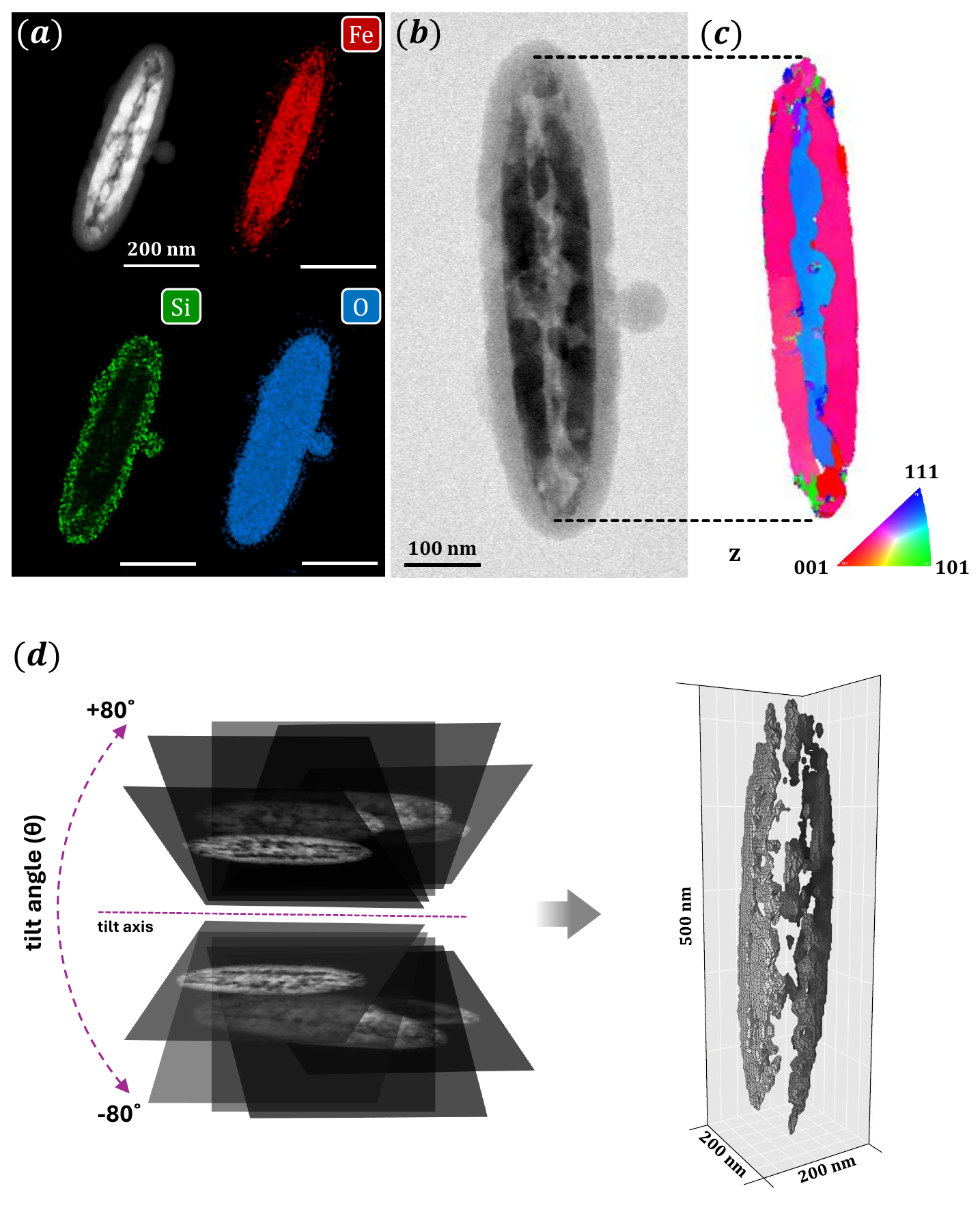}
    \end{center}
	\caption{Structural and morphological characterization of Fe$_3$O$_4$@SiO$_2$ nanoellipsoids. (a) Representative HAADF-STEM image and corresponding Fe, Si, and O EDXS maps, revealing two Fe$_3$O$_4$ halves separated by a narrow gap within the SiO$_2$ shell. (b) BF-TEM image showing the heterogeneous, cluster-like morphology of the Fe$_3$O$_4$ core. (c) 4D-STEM orientation map of the Fe$_3$O$_4$ core revealing an axial partitioning into crystallographic domains with a pronounced [011] texture in the two halves and an effective [111] texture in the interfacial region. (d) Representative HAADF-STEM tilt-series data and the resulting electron-tomographic reconstruction used to generate the physically scaled surface mesh of the nanoellipsoid used further for micromagnetic simulations.
}
	\label{fig:fig1}
\end{figure*}
\begin{figure} 
    \begin{center}
	\includegraphics[width=160mm]{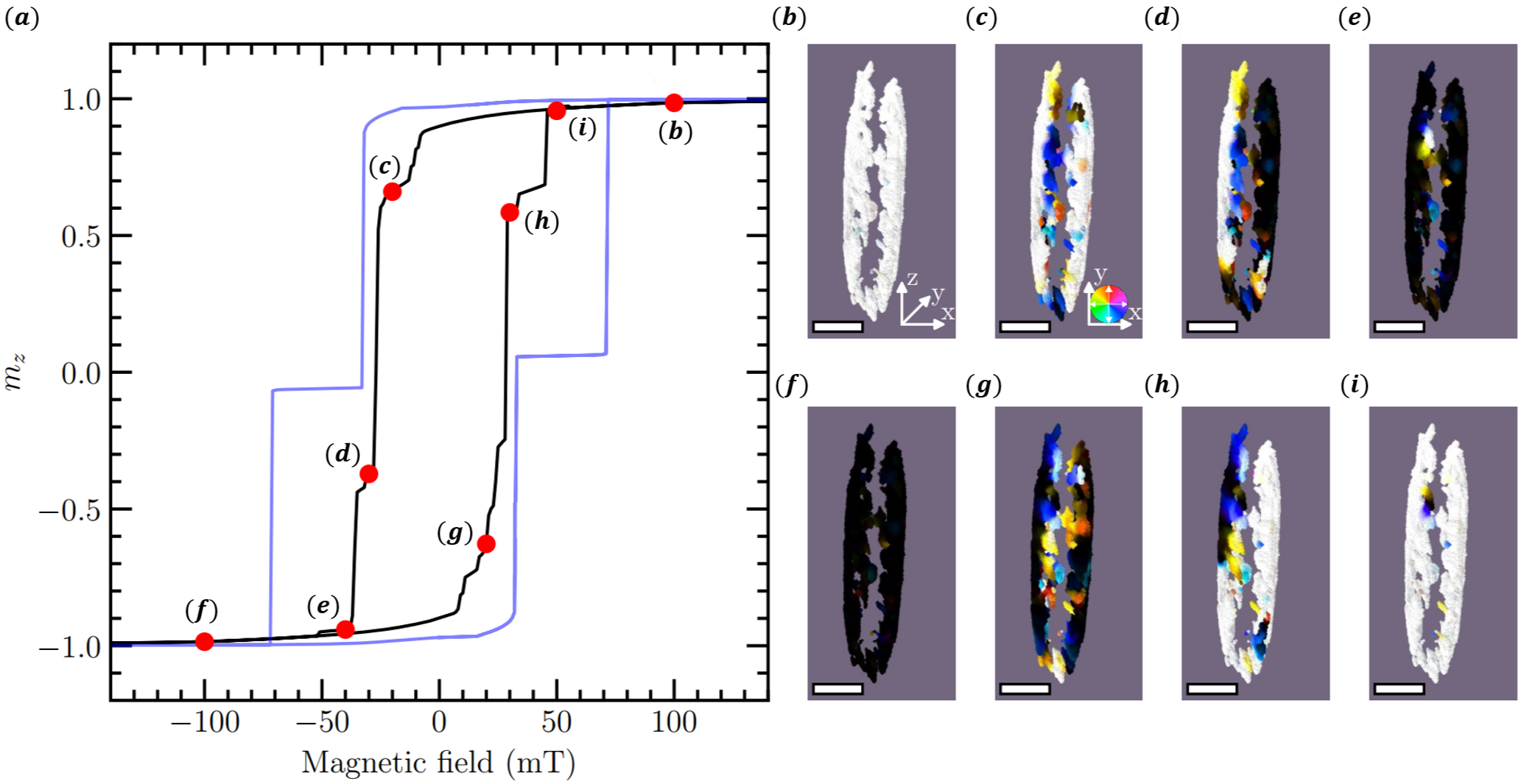}
    \end{center}
	\caption{Simulated hysteresis loop of the tomography-derived digital twin (black) compared to the idealized geometry from \cite{Steinkraus2025} (blue). Red markers indicate magnetic fields at which equilibrium magnetization configurations were extracted. Panels (b-i) show the evolution of the magnetization during reversal for selected field values. The scale bar represents 100 nm. }
	\label{fig:fig2}
\end{figure}

The Fe$_3$O$_4$@SiO$_2$ nanoellipsoids investigated here were taken from the same synthesis batch as those studied previously by Steinkraus et al. \cite{Steinkraus2025}. Their characteristic two-halves morphology develops during the topotactic transformation of monoclinic ($I2/m$) $\beta$-FeOOH into inverse-spinel cubic ($Fd\bar{3}m$) Fe$_3$O$_4$, resulting in two ferrimagnetic halves separated by a narrow gap. For electron microscopy, the nanoellipsoids were dispersed in ethanol and deposited onto a carbon-supported grid.\\
Figure \ref{fig:fig1}a shows a representative high-angle annular dark-field (HAADF) scanning TEM (STEM) image of a Fe$_3$O$_4$@SiO$_2$ nanoellipsoid together with the corresponding energy-dispersive X-ray spectroscopy (EDXS) maps of Fe, Si, and O, confirming the split-core morphology within the SiO$_2$ shell. The Fe$_3$O$_4$ halves exhibit a fragmented internal structure, as evidenced by the heterogeneous, cluster-like contrast in the bright-field (BF) TEM image in Figure \ref{fig:fig1}b.\\
Consistent with this morphology, the four-dimensional STEM (4D-STEM) orientation map in Figure \ref{fig:fig1}c reveals axial partitioning into crystallographic domains with a pronounced [011] texture within the two Fe$_3$O$_4$ halves. The interfacial region instead exhibits an effective [111] texture, attributed to crystallites only a few nanometers in size located within the gap between the two halves.\\
In order to develop a digital twin of two ferrimagnetic halves, the tilt-series of  HAADF STEM images recorded from a single nanoellipsoid was recorded along the long axis at a tilt range of $\pm$80 degrees (Fig. \ref{fig:fig1}d). The tilt series data were reconstructed using the simultaneous iterative reconstruction technique (SIRT) implemented in ETSpy \cite{ETSpy}, a HyperSpy extension package \cite{hyperspy}, using the ASTRA Toolbox. These data were transformed into a reduced volumetric representation using a custom Python workflow, from which the final surface mesh ($\sim$3.4×10$^{4}$ vertices, $\sim$6.7×10$^{4}$ faces) was reconstructed using the marching cubes algorithm and visualized with preserved physical scaling.\\
The tomography reconstruction was used to generate a digital twin of the nanoellipsoid, which served as the geometrical input for micromagnetic simulations performed using Mumax3 \cite{vansteenkiste2014design}. Material parameters representative of magnetite were employed, with an exchange stiffness of $A_{ex} = 1.2\times10^{-11} J/m$ and a saturation magnetization of $M_s = 4.8\times10^{5} A/m$ \cite{niraula2021engineering}, corresponding to an exchange length of $l_{ex} = 9.1$ nm. Magnetocrystalline anisotropy was neglected because shape anisotropy dominates the magnetic response of the elongated structure. A cell size of $(4\times4\times4)$ nm$^{3}$, below the exchange length, was used to resolve the magnetization texture and particle morphology. The particle long axis and the applied magnetic field were aligned along the z-direction. At each field step, the magnetization was relaxed starting from the equilibrium state obtained at the preceding field step.\\
The hysteresis loop calculated for the tomography-derived digital twin is shown by the black curve in Figure \ref{fig:fig2}a. To resolve the magnetization-reversal process, the field interval between $\pm$400 mT was sampled in $1$ mT increments, while larger field steps of $1$ T were used in the saturated regions. For comparison, the blue curve shows the hysteresis loop calculated previously for a manually constructed model based on 2D TEM projections of Fe$_3$O$_4$@SiO$_2$ nanoellipsoids from the same synthesis batch \cite{Steinkraus2025}. This idealized model exhibits two distinct switching events at $32.5\pm0.5$ and $71.5\pm0.5$ mT, producing a plateau at a normalized magnetization of approximately 0.04. In contrast, the tomography-derived digital twin shows no clearly resolved plateau, indicating a substantially narrower field interval over which the two halves adopt oppositely oriented magnetization configurations.\\
Selected magnetization configurations along the simulated hysteresis loop are marked by red dots in Figure \ref{fig:fig2}a and shown in Figures \ref{fig:fig2} (b-i) for applied fields of $+100$, $-20$, $-30$, $-50$, $-100$, $20$, $30$, and $50$ mT, respectively. At $\pm100$ mT, the nanoellipsoid is nearly saturated, with the magnetization predominantly aligned with the applied field. At $\pm20$ mT, localized deviations from the field direction emerge, particularly in regions of pronounced surface curvature. Near $\pm30$ mT, the shorter half is predominantly aligned with the applied field, whereas substantial regions of the longer half retain the opposite orientation, giving rise to an intermediate antiparallel-like configuration. At $\pm50$ mT, both halves are predominantly aligned with the applied field, although localized deviations persist near geometrical protrusions.\\
The reversal process is governed by the interplay between localized dipole-dipole coupling and the shape anisotropy of the two ferrimagnetic halves. Because the halves are separated by a narrow nonmagnetic gap, direct exchange coupling between them is absent; nevertheless, their stray fields strongly influence the switching sequence and stabilize an antiparallel configuration over a finite field interval. On the descending branch, this configuration occurs near $-30$ mT, whereas the corresponding transition occurs at a slightly different field magnitude on the ascending branch. Since no exchange bias or other explicit symmetry-breaking interaction was included, this small asymmetry is attributed to numerical discretization, finite field-step effects, and the selection of closely competing metastable configurations during the field sweep.\\
The realistic particle morphology further promotes spatially nonuniform reversal. Surface curvature and geometrical protrusions locally modify the demagnetizing field and provide preferential sites for reversal nucleation. The larger aspect ratio of the longer half gives rise to stronger shape anisotropy, contributing to its larger switching field. In the experimental nanoellipsoids, the polycrystalline microstructure and associated grain boundaries may additionally influence domain nucleation and propagation \cite{schrefl1999sim}. Comparison with the idealized model therefore demonstrates that variations in gap width, surface curvature, and relative two-halves geometry can substantially modify the dipolar interaction and magnetization-reversal pathway.
\begin{figure} 
    \begin{center}
	\includegraphics[width=140mm]{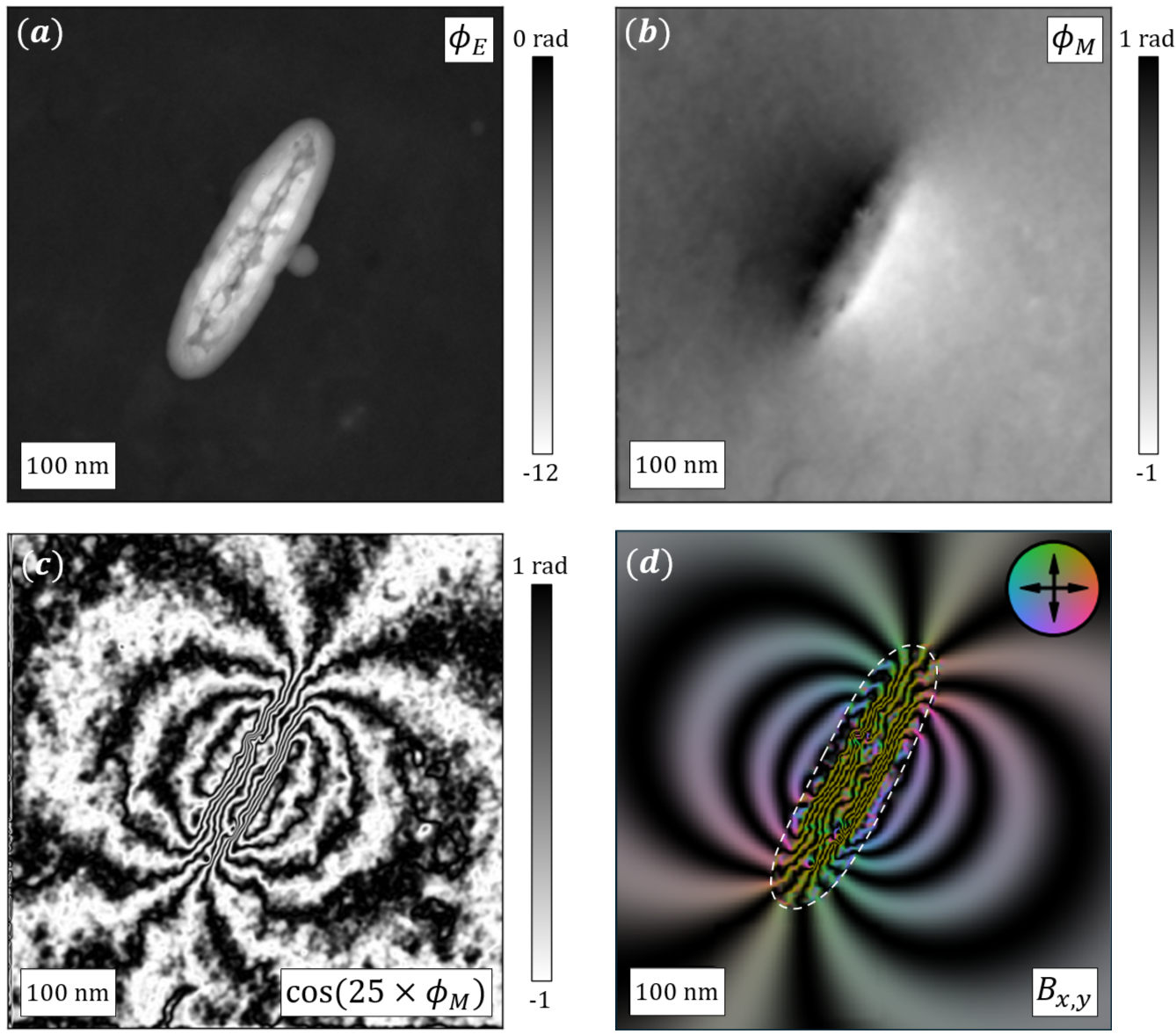}
    \end{center}
	\caption{(a) Electrostatic and (b) magnetic phase images of a representative Fe$_3$O$_4$@SiO$_2$ nanoellipsoid. (c) Magnetic equiphase contour map calculated as ($\cos(25\times\phi_M)$) from the magnetic phase image in (b). (d) Direction and magnitude of the projected in-plane magnetic induction, ($B_{x,y}$). The contour spacing in (d) is (2$\pi/25$) rad. The white dashed line marks the outer edge of the SiO$_2$ shell.
}
	\label{fig:fig3}
\end{figure}
\begin{figure} 
    \begin{center}
	\includegraphics[width=160mm]{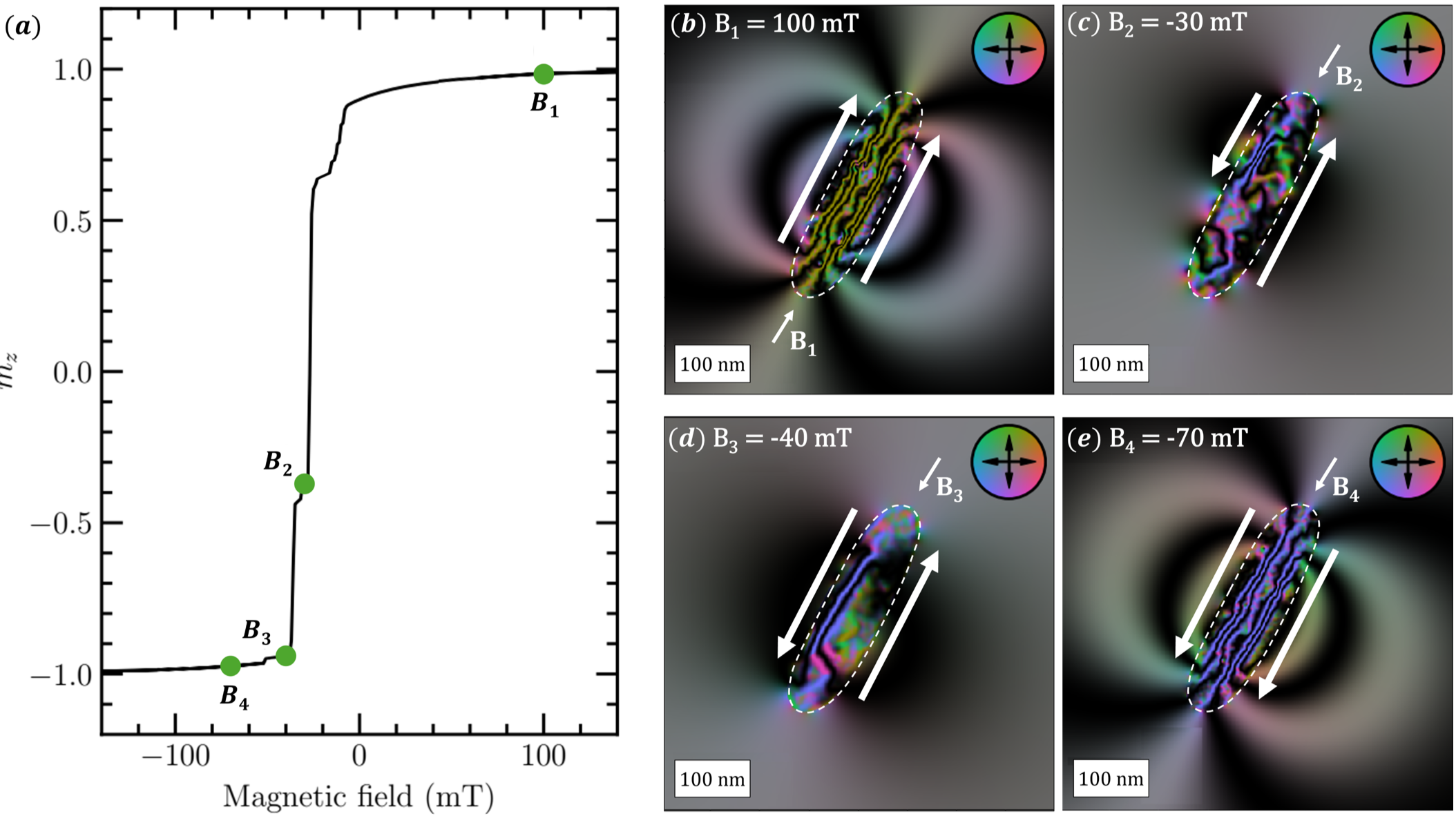}
    \end{center}
	\caption{(a) Descending branch of the simulated hysteresis loop, with green markers indicating the magnetic fields applied sequentially during the experiment. (b–e) Magnetic induction maps of a representative Fe$_3$O$_4$@SiO$_2$ nanoellipsoid obtained after sequential field application: (b) the initial parallel state after saturation at ($B_1 = 100$) mT; (c) localized reversal in the left half after ($B_2 = -30$) mT; (d) the antiparallel configuration after ($B_3 = -40$) mT, with the left half fully reversed and the right half unchanged; and (e) the fully reversed parallel configuration after ($B_4 = -70$) mT. The contour spacing is ($\pi/7$) rad. The white dashed line marks the outer edge of the SiO$_2$ shell.
}
	\label{fig:fig4}
\end{figure}
To experimentally test the magnetic configurations predicted by the tomography-based micromagnetic model, off-axis electron holography \cite{kovacs2018magnetic,zheng2020magnetic} measurements were performed on an individual Fe$_3$O$_4$@SiO$_2$ nanoellipsoid under magnetic field-free conditions (Lorentz mode) in an image aberration-corrected TEM \cite{holo} operated at 300 kV (Thermo Fisher Scientific Titan 60-300) equipped with a double-biprisms unit. Electron holograms were recorded using a direct electron counting detector \cite{chang2016performance} (Ametek (Gatan) K2 IS) in 4k x 4k pixel resolution.\\
The magnetizing process was performed \textit{in situ} by tilting the nanoellipsoid to apply an external magnetic field parallel to its easy axis in both forward ($B_{fow}$) and reverse ($B_{rev}$) directions, as schematically shown in SI (Fig. S1). The magnetic field was applied using the conventional objective lens of the microscope. Stacks of 10 electron holograms (each acquired for 2 s) were recorded after the nanoellipsoid (as the object) was magnetized in the forward and reverse directions, and the supported carbon film (as the reference). The recorded data were processed using a standard Fourier filter method \cite{kovacs2018magnetic}. The stacks were aligned and averaged to improve the signal-to-noise ratio of the reconstructed phase images.\\
The reconstructed total phase images of the forward and reverse beam directions were used to obtain the electrical phase map ($\phi_E$) by taking half of the sum of the two phase images (Fig. \ref{fig:fig3}a) and to obtain the magnetic phase map ($\phi_M$) by taking half of the difference between the two phase images (Fig. \ref{fig:fig3}b). A phase contour map $\cos(25\times\phi_M)$, shown in Figure \ref{fig:fig3}c, is constructed from the magnetic phase (Fig. \ref{fig:fig3}b) and shows the equiphase contour lines within and around the nanoellipsoid. Figure \ref{fig:fig3}d shows the phase gradient $\nabla_{x,y}$$\phi$ related to the projected magnetic induction $B_{x,y}$. The color represents the local induction direction. The field lines show the magnetic state similar to a bar magnet, while the two halves are clearly separated in two sets of parallel field lines inside the nanoellipsoid. \\
The magnetic fields for the \textit{in situ} reversal experiment were selected from the descending branch of the simulated hysteresis loop and are indicated by green markers in Figure \ref{fig:fig4}a. First, the nanoellipsoid was saturated at $B_1 = 100$ mT, producing the parallel magnetic configuration shown in Figure \ref{fig:fig4}b. The field was then reversed to $B_2 = -30$ mT to initiate magnetization reversal, corresponding to state 2 of the simulated loop. The magnetic phase-difference image in Figure \ref{fig:fig4}c reveals localized reversal within the left half. Because the phase-subtraction procedure highlights only changes in the magnetic configuration, regions that remain unchanged, including the right half, exhibit no residual magnetic phase shift ($\phi_m = 0$).\\
Increasing the reverse field to $B_3 = -40$ mT produced the antiparallel configuration shown in Figure \ref{fig:fig4}d, corresponding to state 3 in the simulated loop. At this field, reversal of the left half was complete, whereas the magnetization of the right half remained unchanged. The spatially localized and nonuniform contrast indicates that reversal proceeds through domain nucleation and propagation, likely influenced by the polycrystalline microstructure, grain boundaries, and edge irregularities of the halves.\\
At $B_4 = -70$ mT, corresponding to state 4 of the simulated loop, the right half also reversed. The reversal process was therefore complete, resulting in the fully reversed parallel configuration shown in Figure \ref{fig:fig4}e. Both halves are aligned in the same direction, opposite to their initial orientation in Figure \ref{fig:fig4}a.\\
On this basis, the experimentally measured magnetic configurations can be directly compared with the micromagnetic predictions. Electron holography confirms the simulated sequence of parallel, antiparallel, and fully reversed parallel configurations. The experimentally observed reversal is, however, strongly localized and nonuniform, indicating that local structural features of the Fe$_3$O$_4$ halves influence domain nucleation and propagation.\\
Comparison with the previously used idealized geometry shows that taking into account the realistic 3D morphology strongly affects the switching behavior. While both models reproduce sequential reversal of the two ferrimagnetic halves, the tomography-derived digital twin predicts a substantially narrower field range for the antiparallel configuration (Fig.\ref{fig:fig4}d). Importantly, the particles investigated here originate from the same synthesis batch as those used to construct the previous 2D-derived model \cite{Steinkraus2025}, allowing the influence of geometrical representation to be assessed without introducing major differences in particle synthesis. The comparison therefore indicates that the stability of the intermediate magnetic state is highly sensitive to the detailed two-halves shape, surface curvature, and gap geometry, which modify the local demagnetizing fields and dipole-dipole interaction.\\
The experimentally observed localized and nonuniform reversal (Fig.\ref{fig:fig4}) further indicates that morphology alone does not capture all aspects of the switching process. The present micromagnetic model reproduces the experimentally reconstructed 3D shape but does not explicitly include the polycrystalline grain structure, grain-dependent magnetocrystalline anisotropy, or possible local variations in magnetic parameters. These features may contribute to the experimentally observed nucleation and propagation of reversed regions. Incorporating crystallographic information from 4D-STEM into future grain-resolved micromagnetic models could therefore provide an even more complete description of the reversal process.\\
On this basis, we conclude that idealized geometries can reproduce the overall switching sequence but may overestimate the stability of intermediate magnetic configurations and miss localized reversal processes. The tomography-derived model provides a more realistic description of the field-dependent magnetic response, while electron holography directly verifies the occurrence of the predicted parallel and antiparallel configurations. Taken together, the results demonstrate that relatively small geometrical variations can substantially modify the stability and reversal of dipole-dipole-coupled magnetic states.\\
In summary, we have demonstrated a correlative approach that combines electron tomography, micromagnetic simulations, and off-axis electron holography to link the 3D morphology of an individual Fe$_3$O$_4$@SiO$_2$ nanoellipsoid to its magnetic switching behavior. For these nanoellipsoids, the ability to stabilize both parallel and antiparallel configurations is particularly relevant to potential biomedical applications. The antiparallel state can reduce the external stray field and thereby decrease interparticle magnetic interactions, whereas the parallel state provides a larger magnetic response under an applied field. Control of the 3D morphology therefore offers a route to tune the balance between low remanent magnetic interactions and a strong field-induced response.

\section*{Acknowledgements}

The authors acknowledge the financial support of the German Research Foundation (DFG) in the framework of CRC/TRR 270 "Hysteresis Design of Magnetic Materials for Efficient Energy Conversion - HoMMage" Project No. 405553726 (project Z02). V.S. acknowledges the financial support from grant PID2023-148554OB-I00 funded by MICIU/AEI/10.13039/501100011033, from grant ED431B 2024/27 funded by the Xunta de Galicia Regional Government and from the project HORIZON-MSCA-2023-SE-01 BIOCOCOMER (project number 101182806), funded by the European Union. A.K. and R.D.-B. are grateful for funding from the European Research Council under the EU’s Horizon 2020 Research and Innovation Programme (Grant no. 856538, project ”3D MAGiC“). Helpful discussions with Malika Khelfallah and Alexander Clausen are acknowledged.

\printbibliography

\newpage
\renewcommand{\thefigure}{S\arabic{figure}}
\setcounter{figure}{0}
\section*{Supporting information}

\subsection{TEM and magnetic imaging}
\begin{figure*}[h]
\centering
\includegraphics[width=\textwidth]{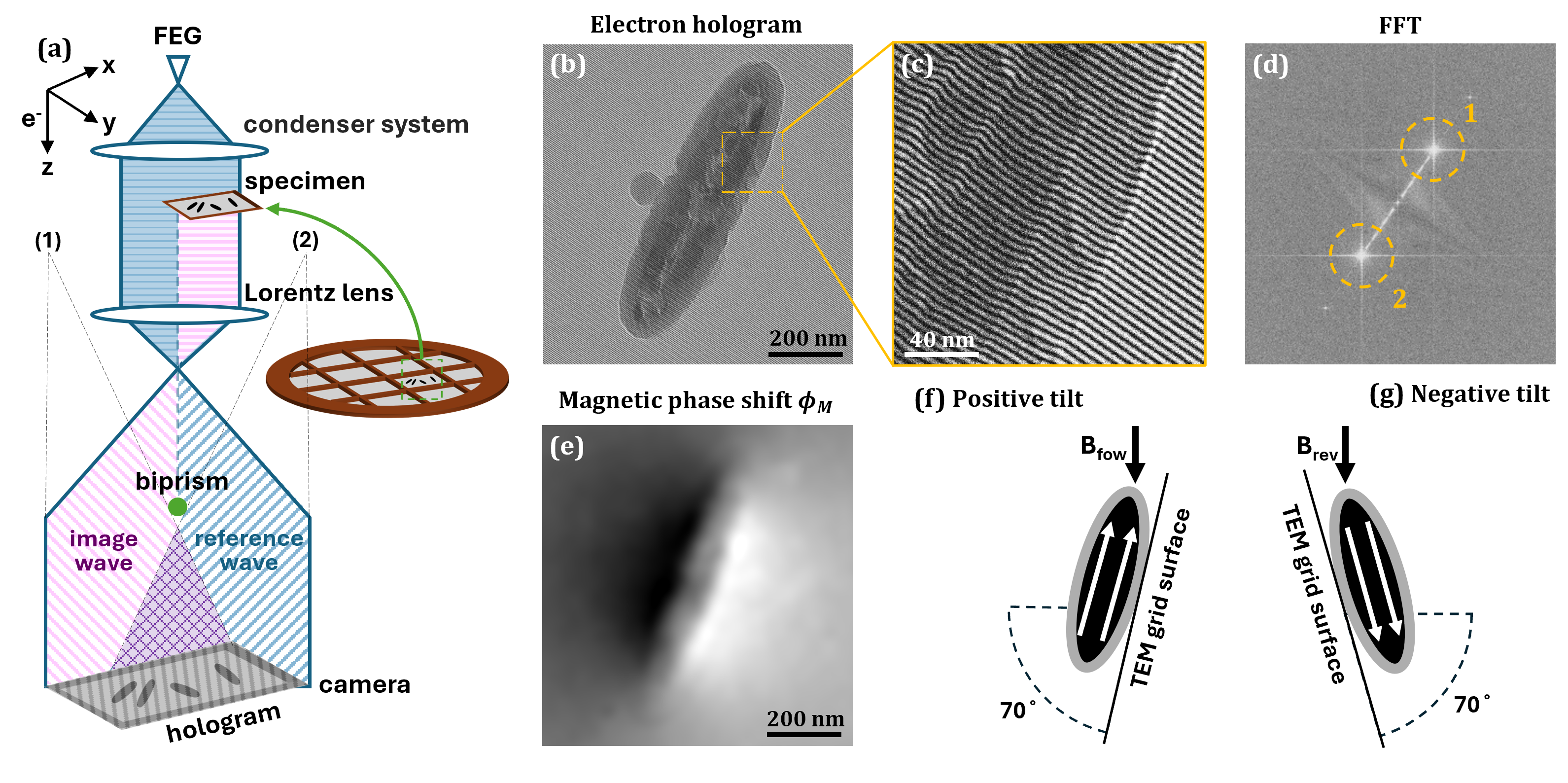}
\caption{(a) Schematic of the off-axis electron-holography setup, in which the electron biprism overlaps the object wave transmitted through the nanoellipsoid with a reference wave passing through an adjacent specimen-free region. (b) Representative electron hologram of a single Fe$_3$O$_4$@SiO$_2$ nanoellipsoid. (c) Enlarged region of (b) showing the interference fringes across the particle. (d) Fourier transform of the hologram showing the two sidebands (1 and 2) containing the complex object-wave information. (e) Reconstructed total phase image obtained by selecting and inverse Fourier transforming one of the sidebands. (f, g) Schematic representation of the nanoellipsoid magnetized in opposite directions by tilting the specimen in the magnetic field of the objective lens. The opposite magnetic configurations were used to separate the magnetic and electrostatic contributions to the reconstructed phase.}
\label{fig:fig}
\end{figure*}

The magnetic field free condition (Lorentz mode) at the specimen location was obtained by turning of the conventional objective lens of the microscope. Imaging is achieved using the aberration corrector unit. A gold-coated quartz biprism positioned close to a conjugate image plane was biased at 96 V, resulting in an interference-fringe spacing of approximately 2.7 nm. The $C_S$ image corrector provided a spatial resolution approaching ($\sim$1) nm under the selected holographic conditions. Figure \ref{fig:fig}(a) illustrates the principle of off-axis electron holography. The electron biprism overlaps an object wave transmitted through the nanoellipsoid with a reference wave passing through an adjacent region free of the specimen. The resulting interference pattern contains both amplitude and phase information of the electron wave. For a thin, weakly diffracting specimen, the reconstructed phase shift can be written as
\[
\varphi(x,y)=\varphi_E(x,y)+\varphi_M(x,y)=C_E\int_{-\infty}^{+\infty}V(x,y,z),dz
-\frac{e}{\hbar} \int_{-\infty}^{+\infty}A_z(x,y,z)\,dz ,
\]
where $V(x,y,z)$ is the electrostatic potential, $A_z(x,y,z)$ is the component of the magnetic vector potential parallel to the electron-beam direction, $C_E$ is the electron-interaction constant, $e$ is the elementary charge, and $\hbar$ is the reduced Planck constant.\\

The holograms were reconstructed in Fourier space  using a standard Fourier filter method in LiberTEM-holo \cite{clausen2020libertem} and EMPyRe \cite{empyre}. The Fourier transform of the hologram contains two sidebands carrying the complex object-wave information, labeled 1 and 2 in Figure \ref{fig:fig}(d). One sideband was selected and inverse Fourier transformed to recover the complex object wave and the corresponding total phase image, as shown in Figure \ref{fig:fig}(e). To separate the electrostatic and magnetic phase contributions, phase images were acquired for opposite magnetic configurations of the nanoellipsoid. The two configurations were obtained by reversing the direction of magnetization along the particle long axis, as illustrated schematically in Figure \ref{fig:fig}(f, g). Reversal of the magnetization changes the sign of the magnetic phase contribution while leaving the electrostatic contribution unchanged. The reconstructed total phase images can therefore be expressed as

\[
\varphi_1=\varphi_E+\varphi_M
\]
and
\[
\varphi_2=\varphi_E-\varphi_M .
\]
The electrostatic and magnetic contributions are therefore obtained as
\[
\varphi_E=\frac{\varphi_1+\varphi_2}{2}
\]
and
\[
\varphi_M=\frac{\varphi_1-\varphi_2}{2}.
\]
The projected in-plane magnetic induction was determined from the spatial derivatives of the magnetic phase according to
\[
B_x^{\mathrm{proj}}=
\frac{\hbar}{e}\frac{\partial\varphi_M}{\partial y},
\qquad
B_y^{\mathrm{proj}}=
-\frac{\hbar}{e}\frac{\partial\varphi_M}{\partial x}.
\]
These quantities represent the magnetic induction integrated along the electron-beam direction.




  

\end{document}